\documentclass[sn-nature]{sn-jnl}

\usepackage{graphicx}%
\usepackage{multirow}%
\usepackage{amsmath,amssymb,amsfonts}%
\usepackage{amsthm}%
\usepackage{mathrsfs}%
\usepackage[title]{appendix}%
\usepackage{xcolor}%
\usepackage{textcomp}%
\usepackage{manyfoot}%
\usepackage{booktabs}%
\usepackage{algorithm}%
\usepackage{algorithmicx}%
\usepackage{algpseudocode}%
\usepackage{listings}%
\usepackage{gensymb}
\usepackage{comment}
\usepackage{lineno}
\usepackage{soul}
\usepackage{pdfpages}
\usepackage{fix-cm}
\usepackage{url}
\usepackage{hyperref}

\begin{document}

\title{Overview of the new $\alpha$-scattering measurements on the $^4$He(0$^+_2$) state: from experiment to ab initio theories}

\author[1,2]{\fnm{F.} \sur{Cappuzzello}} 
\author*[1,2]{\fnm{V.} \sur{Soukeras}} \email{vasileios.soukeras@lns.infn.it}
\author[3,4]{\fnm{S.} \sur{Bacca}} 
\author[2]{\fnm{D.} \sur{Carbone}} 
\author[2]{\fnm{M.} \sur{Cavallaro}} 
\author[5]{\fnm{L. C.} \sur{Chamon}} 
\author[1,6]{\fnm{I.} \sur{Lombardo}} 
\author[7,8]{\fnm{G.} \sur{Orlandini}} 
\author[9]{\fnm{M.} \sur{Viviani}}
\author[2]{\fnm{C.} \sur{Agodi}} 
\author[10]{\fnm{H -W.} \sur{Becker}} 
\author[2]{\fnm{G. A.} \sur{Brischetto}} 
\author[2]{\fnm{S.} \sur{Calabrese}} 
\author[11]{\fnm{C.} \sur{Ciampi}}
\author[12,13]{\fnm{M.} \sur{Cicerchia}} 
\author[14]{\fnm{M.} \sur{Cinausero}} 
\author[2]{\fnm{I.} \sur{Ciraldo}} 
\author[15,16]{\fnm{D.} \sur{Dell’Aquila}} 
\author[2]{\fnm{M.} \sur{Fisichella}} 
\author[11]{\fnm{C.} \sur{Frosin}} 
\author[2,17]{\fnm{A.} \sur{Hacisalihoglu}} 
\author[18]{\fnm{M.} \sur{Hilcker}} 
\author[9]{\fnm{A.} \sur{Kievsky}}
\author[19,20]{\fnm{Y.} \sur{Kucuk}} 
\author[14]{\fnm{T.} \sur{Marchi}}  
\author[1,2,21]{\fnm{O.} \sur{Sgouros}} 
\author[2]{\fnm{A.} \sur{Spatafora}} 
\author[2]{\fnm{D.} \sur{Torresi}} 
\author[15,16]{\fnm{M.} \sur{Vigilante}} 
\author[20]{\fnm{A.} \sur{Yildirim}}

\affil[1]{\orgdiv{Dipartimento di Fisica e Astronomia “Ettore Majorana”}, \orgname{Università di Catania}, \orgaddress{\city{Catania}, \country{Italy}}}

\affil[2]{\orgname{INFN – Laboratori Nazionali del Sud (LNS)}, \orgaddress{\city{Catania}, \country{Italy}}}

\affil[3]{\orgdiv{Institut für Kernphysik}, \orgname{Johannes Gutenberg-Universität Mainz}, \orgaddress{\city{Mainz}, \country{Germany}}}

\affil[4]{\orgdiv{Helmholtz-Institut Mainz}, \orgname{Johannes Gutenberg-Universität Mainz}, \orgaddress{\city{Mainz}, \country{Germany}}}

\affil[5]{\orgdiv{Departamento de Física Nuclear}, \orgname{Instituto de Física da Universidade de São Paulo}, \orgaddress{\city{São Paulo}, \country{Brazil}}}

\affil[6]{\orgname{INFN – Sezione di Catania}, \orgaddress{\city{Catania}, \country{Italy}}}

\affil[7]{\orgdiv{Dipartimento di Fisica}, \orgname{Università di Trento}, \orgaddress{\city{Trento}, \country{Italy}}}

\affil[8]{\orgname{INFN - Trento Institute for Fundamental Physics and Applications (TIFPA)}, \orgaddress{\city{Trento}, \country{Italy}}}

\affil[9]{\orgname{INFN – Sezione di Pisa}, \orgaddress{ \city{Pisa}, \country{Italy}}}

\affil[10]{\orgname{Ruhr-Universitat Bochum}, \orgaddress{\city{Bochum}, \country{Germany}}}

\affil[11]{\orgname{INFN – Sezione di Firenze}, \orgaddress{\city{Firenze}, \country{Italy}}}

\affil[12]{\orgname{Dipartimento di Fisica e Astronomia, Università di Padova}, \orgaddress{\city{Padova}, \country{Italy}}}

\affil[13]{\orgname{INFN – Sezione di Padova}, \orgaddress{\city{Padova}, \country{Italy}}}

\affil[14]{\orgname{INFN – Laboratori Nazionali di Legnaro (LNL)}, \orgaddress{\city{Legnaro}, \country{Italy}}}

\affil[15]{\orgname{Dipartimento di Fisica "Ettore Pancini", Università degli Studi di Napoli “Federico II”}, \orgaddress{\city{Napoli}, \country{Italy}}}

\affil[16]{\orgname{INFN – Sezione di Napoli}, \orgaddress{\city{Napoli}, \country{Italy}}}

\affil[17]{\orgname{Institute of Natural Science, Karadeniz Teknik Universitesi}, \orgaddress{\city{Trabzon}, \country{Turkey}}}

\affil[18]{\orgdiv{Department of Physics, Institute for Nuclear Physics}, \orgname{Technische Universität Darmstadt}, \orgaddress{\city{Darmstadt}, \country{Germany}}}

\affil[19]{\orgname{Turkish Accelerator and Radiation Laboratory (TARLA)}, \orgaddress{\city{Gölbaşı/Ankara}, \country{Turkiye}}}

\affil[20]{\orgname{Akdeniz University}, \orgaddress{\city{Antalya}, \country{Turkiye}}}

\affil[21]{\orgdiv{Department of Physics}, \orgname{University of Ioannina}, \orgaddress{\city{Ioannina}, \country{Greece}}}

\abstract{Understanding nuclear interactions is essential for describing the behavior of matter at a microscopic level as well as for gaining a deeper insight into the universe. A new study, recently published in Nature Communications \cite{cap2026nat17}, which focuses on the first excited resonant state of the $^4$He nucleus, offers an important contribution to the understanding of nuclear interactions. Here we present an overview of this work along with further experimental details and future perspectives. This comprehensive analysis addresses some open questions in the description of the $^4$He(0$^+_2$) state, providing new data of unprecedented sensitivity with the aim to benchmark and improve models of nuclear physics.}

\maketitle

\section{Introduction}
The $^4$He nucleus is one of the simplest and most stable nuclei. It was initially produced in large quantities during Big Bang Nucleosynthesis \cite{ili2007} while, its production continues in astrophysical environments being a key component of stellar matter as well as through the $\alpha$ decay process of radioactive elements. The $^4$He nucleus has also an important role in clustering in light and medium mass nuclei \cite{fre2010sch5}. \par

$^4$He ground state (0$^+_1$) can be modeled in terms of four nucleons (two protons and two neutrons), solving the quantum mechanical four-body problem, a problem that can be solved ab initio \cite{kam2001prc64,pud1995prl74,wir1995prc51,epe2009rmp91,ham2020rmp92}. Nowadays, the properties of $^4$He(0$^+_1$) can be precisely described by ab initio nuclear theories \cite{mar2021prc103,kie2008jpg35}. On the other hand, the description of the $^4$He first excited state (0$^+_2$) remains a more difficult task \cite{cap2026nat17}. The $^4$He(0$^+_2$) state has a centroid-energy slightly above the proton-emission threshold ($S_p$ = 19.813 MeV) but, below the neutron emission threshold ($S_n$ = 20.578 MeV). The unbound nature of such a state complicates a lot the theoretical calculations \cite{due2025prc} and different results are obtained when the centroid-energy ($E_r$) and width ($\mathit{\Gamma}_r$) are calculated, depending on the method used and the implemented nuclear force \cite{due2025prc,hiy2004prc70,bac2013prl110,Aoy2016ptep2016,viv2020prc102,mic2023prl131,mei2024prl132}. In particular, even for $^4$He, theory struggles to reproduce all the known properties ($E_r$, $\mathit{\Gamma}_r$, and form factor $F_M$) of the 0$^+_2$ state. Apart from that, significant discrepancies can be found also in the experimental determination of the $E_r$ and $\mathit{\Gamma}_r$ using electrons \cite{fro1965pl19,fro1968npa110,wal1970plb31,kob1983npa405,keg2023prl130}, protons \cite{Wil1966} or $\alpha$ - particles \cite{gro1969pr178,bau1981npa368} as projectiles. An evaluation of the previous measurements is given is Ref. \cite{til1992npa541} while, a schematic and recent overview is presented in Ref. \cite{cap2026nat17}.\par

Inelastic scattering is considered to be the ideal tool to populate and study the $^4$He(0$^+_2$) state \cite{cap2026nat17}. But, which is the ideal projectile ? The electron as projectile has the advantage of being perturbative, allowing for a direct connection of the cross section to the target properties. On the other hand, $\alpha$ scattering offers larger cross-sections, a better state-selectivity and sensitivity to the density of the resonant state, making it easier to identify the resonant properties. A challenge in an $\alpha$ - $\alpha$ scattering study is the required modeling of the many-body initial and final state interactions. Nevertheless, such a task is feasible within approximations, using known reaction theory models. A multi-channel analysis including measurements of other observables such as elastic scattering and other reaction channels contributing to the overall absorption is a powerful tool which can provide the necessary constraints to the initial and final state interactions.\par

It should be also underlined that since the $^4$He(0$^+_2$) state is located in the continuum (above $S_p$ threshold) two additional issues should be taken into account. From the experimental point of view, an exclusive measurement is necessary to accurately determine the products of the $^4$He + $^4$He $\rightarrow$ $^4$He + $^4$He$^*$ $\rightarrow$ $^4$He + $^3$H + $p$ reaction. The second challenge is related to the fact that other excited states may overlap and/or interfere. However, one may note that in $\alpha$ scattering only isoscalar $T$ = 0 states with $S$ = 0, 1 and $J$ = $L$ can be populated being more selective with respect to electron scattering.\par

Taking into consideration all the above, we performed elastic and inelastic scattering measurements for the $^4$He + $^4$He collision at 53 MeV incident energy ($E_{c.m.}$ = 26.5 MeV). A significant portion of the excitation energy ($E_x$) spectrum was investigated for the first time in an exclusive measurement to explore either the $S_p \le E_x < S_n$ region (on which $^4$He breaks in $^3$H and $p$) or the region $E_x \ge S_n$ (on which $^4$He breaks in either $^3$H and $p$ or $^3$He and $n$). As a result, the $E_r$ and $\mathit{\Gamma}_r$ of the $^4$He(0$^+_2$) were determined with unprecedented sensitivity. Furthermore, new experimental cross - section angular distributions were compared with theoretical calculations within a modeling of the $^4$He + $^4$He collision as a two coupled-channel system composed of the ground state (0$^+_1$) and the first excited state (0$^+_2$), using densities from ab initio theories. The results indicate that densities from chiral effective field theories lead to a good description of the experimental data however, leaving some space for improvements and making a step towards to a full ab initio description of the problem.

\section{Experimental details}

The relevant experiments were performed at the Istituto Nazionale di Fisica Nucleare—Laboratori Nazionali del Sud (INFN-LNS) in Catania (Italy) using an $\alpha$ beam, accelerated at 53 MeV (13.2$A$ MeV) by the K800 Superconducting Cyclotron. The beam current was measured by a Faraday cup mounted 15 cm downstream of the target. Thin metallic films with implanted $^4$He atoms were used as targets. The implantation was performed at Ruhr-Universitat Bochum in Bochum (Germany). The composition of the films was determined by using a 2.0 MeV $\alpha$ - beam, examining the foils before and after the implantation. Furthermore, the $^4$He scattering centers were determined in measurements with a 2.2 MeV proton - beam. More details on the target used and their composition can be found in Refs. \cite{cap2026nat17,sou2021epjw252,sou2023jpcs2586}. The integrity of the targets was verified by similar measurements after the relevant experiments. \par

\begin{figure}[ht!]
  \centering
  \includegraphics[width=0.82\textwidth]{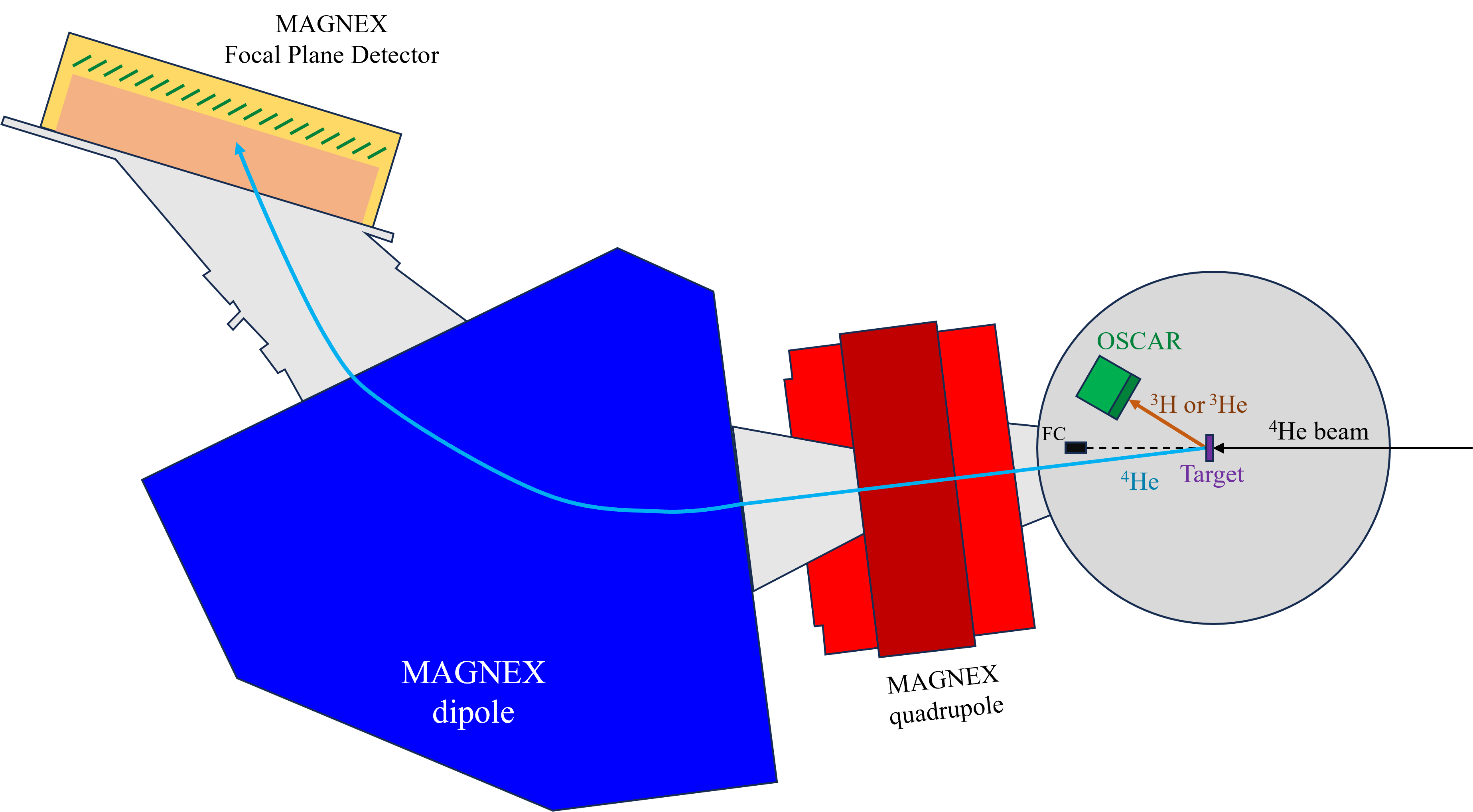}
  \caption{Sketch of the experimental setup for the $\alpha$ inelastic scattering measurements, consisted by the MAGNEX magnetic spectrometer \cite{cap2016epja52} in coincidence with the OSCAR solid state telescope \cite{del2018nima877}. Please note that the scattering chamber is not in scale for a better readability. Figure from Ref. \cite{cap2026nat17}}
  \label{fig:setup}
\end{figure}

The first experiment, conducted at the MAGNEX facility, was dedicated to the elastic scattering measurement in the angular range 6.5$^o$ $\le$ $\theta_{\rm lab}$ $\le$ 45$^o$, corresponding to 13$^o$ $\le$ $\theta_{\rm c.m.}$ $\le$ 90$^o$ in the centre of mass reference frame. The $^4$He ejectiles were analyzed by the MAGNEX magnetic spectrometer \cite{cap2016epja52} and detected by its Focal Plane Detector (FPD) \cite{tor2021nima989}. The MAGNEX FPD consists of a gas-filled tracker followed by a wall of 60 1-mm-thick silicon pad detectors, arranged in a 20 × 3 mode. In the second experiment, the inelastic scattering was studied by performing exclusive measurements between the $^4$He ejectiles measured at MAGNEX FPD (2$^o$ $\leq$ $\theta_{\rm lab}$ $\leq$ 12$^o$) and one of the breakup fragments emitted by the residual $^4$He$^*$ ($^3$H or $^3$He) measured at OSCAR \cite{del2018nima877} array of solid state telescopes (19$^o \le \theta_{\rm lab} \le$ 38$^o$). The particle identification technique is discussed in general at Refs. \cite{del2018nima877,cap2010nima621} and for the present case in Ref. \cite{cap2026nat17}. Finally, the trajectories of the reaction ejectiles were reconstructed and their momenta were deduced at the target position \cite{cap2011nima638}. A sketch of the setup is illustrated in Fig. \ref{fig:setup}.

\begin{figure}[ht!]
  \centering
  \includegraphics[width=0.68\textwidth]{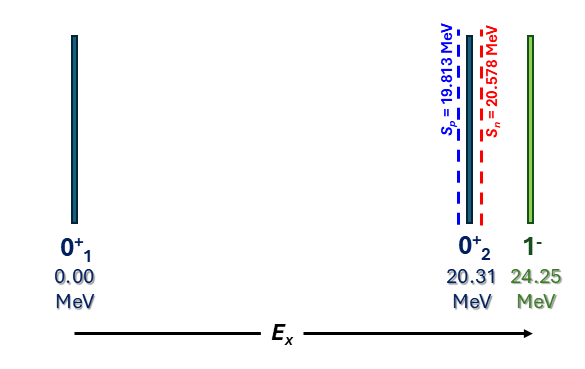}
  \caption{Centroid energies of the $^4$He levels that can be populated and detected by our setup in the $^4$He + $^4$He inelastic scattering experiment. The proton ($S_p$) and neutron ($S_n$) separation thresholds are denoted. With information from \cite{cap2026nat17,til1992npa541}}
  \label{fig:levels}
\end{figure}

It should be noted that a significant portion of the phase space for both the $^3$H + $p$ and $^3$He + $n$ decay modes was simultaneously explored. The resonant states that can be populated (even partially) at the inelastic scattering measurement are illustrated in Fig. \ref{fig:levels}.  The estimation of the background due to other target contaminants was based on a measurement with an ancillary target and it is discussed in details in Ref. \cite{sou2024epjw304}.

\section{Characterization of the $^4$He(0$^+_2$) resonance}
At the energy region under investigation ($E_x \le 26.5 MeV$) the inelastic scattering process is possible via one of the following two modes/branches:
\begin{itemize}
\item $^4$He + $^4$He $\rightarrow$ $^4$He + $^4$He$^*$ $\rightarrow$ $^4$He + $^3$H + $p$ (for $E_x > S_p$) 
\item $^4$He + $^4$He $\rightarrow$ $^4$He + $^4$He$^*$ $\rightarrow$ $^4$He + $^3$He + $n$ (for $E_x > S_n$) 
\end{itemize}
Apparently, for $E_x > S_n$, the two modes are competitive.\par

\begin{figure}[ht!]
  \centering
  \includegraphics[width=0.495\textwidth]{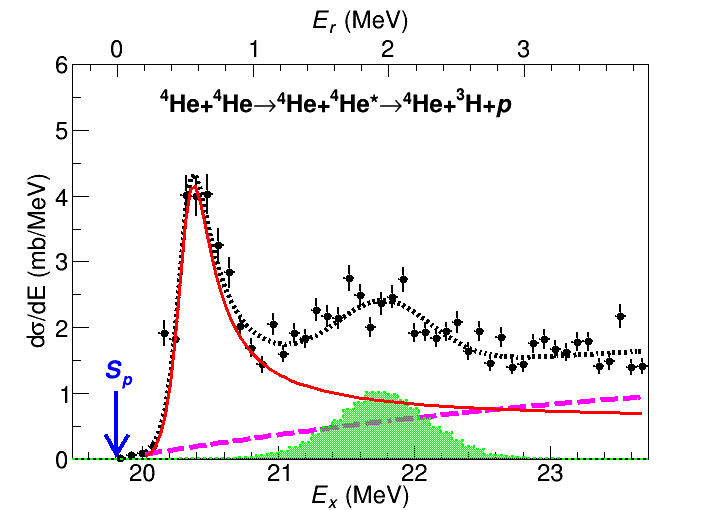}  
  \includegraphics[width=0.495\textwidth]{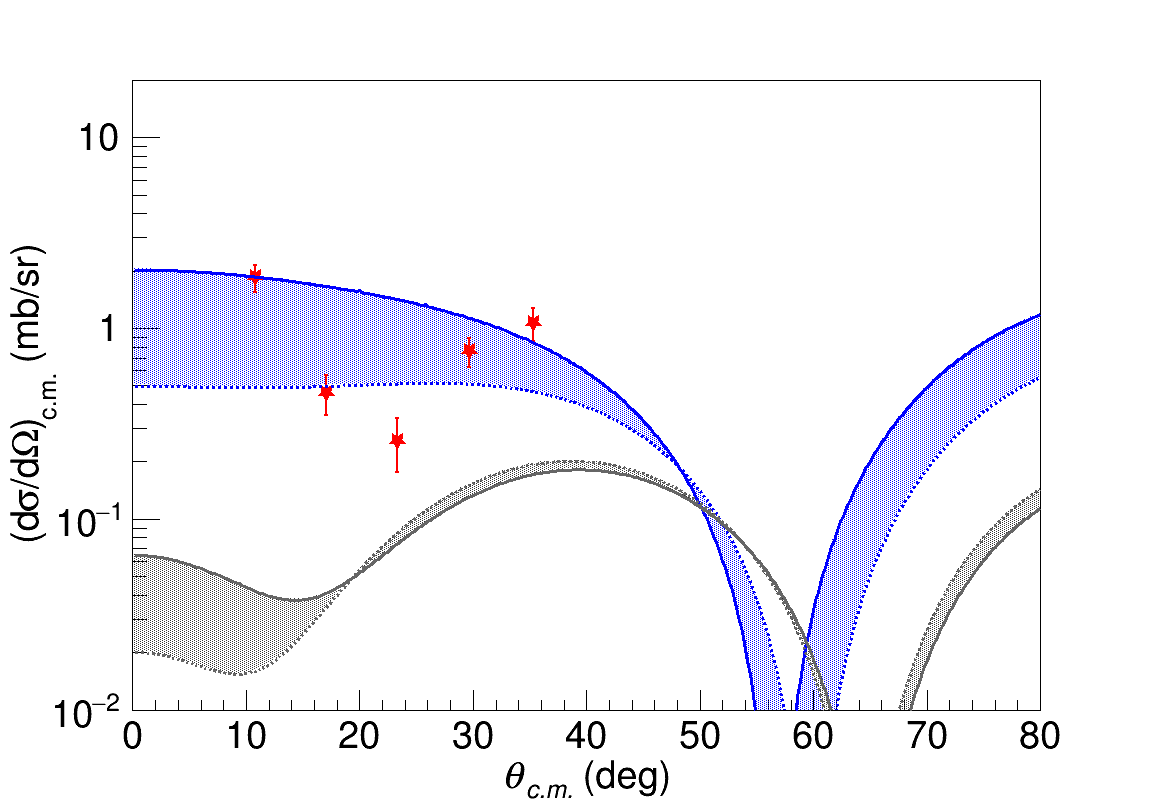}
  \caption{(Left panel) Experimental inelastic scattering spectrum for the $^4$He + $^4$He $\rightarrow$ $^4$He + $^3$H + $p$ channel (black dots) is compared with the sum of three components (black dotted line): 0$^+_2$ resonance and non-resonant breakup (red solid line),  1$^{-}$ resonance ($E_x$ = 24.25 MeV) \cite{har2001} (magenta dashed line) and $^4$He + $^4$He $\rightarrow$ $^3$H + $^5$Li $\rightarrow$ $^4$He + $^3$H + $p$ pick-up break-up transfer \cite{sgo2017epja53} (green hatched area). The $E_r$ (upper horizontal axis in top) refers to the centroid-energy above the $S_p$ threshold which is denoted with the blue arrow. (Right panel) Inelastic scattering angular distribution for the 0$^+_2$ resonance at 53 MeV incident energy. The experimental data, denoted with the red stars are compared with theoretical results obtained using the chiral effective field theory (blue band) and the simplified Hamiltonian (gray band) densities . See text for details. Figures based on Ref. \cite{cap2026nat17}. 
  }
  \label{fig:lineshapeang}
\end{figure}

The experimental setup allows for the exclusive measurement of both branches as well as the reconstruction of the $^4$He excitation energy spectrum with unprecedented low background, high resolution and selectivity. The $^4$He(0$^+_2$) can be populated only in the first mode and the relevant spectrum is presented in Fig. \ref{fig:lineshapeang} (left panel).\par

One may note in Fig. \ref{fig:lineshapeang} that a significant asymmetry is present in the first peak (region of 0$^+_2$ resonance) as a result of interference phenomena between the 0$^+_2$ resonance with the $^{1}S_0$ non-resonant continuum and due to the presence of the tail of the 1$^-$ resonance. The asymmetry and the aforementioned interference was studied implementing a Fano analysis \cite{fan1961pr124,cav2017prl118} resulting to the centroid-energy and width reported in Table \ref{tb:charact}.

\begingroup
\setlength{\tabcolsep}{20pt}
\renewcommand{\arraystretch}{1.5}
\begin{table*}[ht]
\caption{Centroid-energy and width for the $^4$He(0$^+_2$) resonance as obtained in this study (Fano analysis) \cite{cap2026nat17}. \label{tb:charact}}
\begin{tabular}{lll}
\hline
  $E_r$ & 0.50 $\pm$ 0.02 MeV & resonance centroid-energy (above $S_p$) \\
  $E_x$ & 20.31 $\pm$ 0.02 MeV & resonance centroid-energy (above g.s.) \\
  $\mathit{\Gamma_r}$ & 0.29 $\pm$ 0.04 MeV& resonance width \\
  $q_F$ & 2.54 $\pm$ 0.07 & Fano parameter (see Ref. \cite{cap2026nat17} for details) \\
\hline
\end{tabular}
\end{table*}
\endgroup

\section{Experimental cross sections and calculations based on ab initio densities}

The differential cross sections for the 0$^+_2$ resonance as a function of scattering angle were deduced (Fig. \ref{fig:lineshapeang}, right panel) after a careful determination of beam flux, target thickness, solid angle and detection efficiency, the last one following the prescription of Ref. \cite{sgo2017epja53}. The yields were determined in angular steps of 0.5$^o$ for the elastic scattering and 2$^o$ for the inelastic scattering. Only the contribution of the 0$^+_2$ state was considered when the inelastic scattering yields were extracted. This was possible by subtracting the relevant background, mainly originated to the non-resonant breakup, the interference between resonant and non-resonant breakup and the 1$^-$ state.\par

The theoretical differential cross sections (Fig. \ref{fig:lineshapeang}, right panel) were calculated within the coupled channel framework. In particular, the nucleus - nucleus potential was constructed by a double - folding of the nucleon - nucleon interaction with densities from ab initio theories. These belong in two different groups: the first one are the chiral effective field theories (EFT) (\cite{bac2013prl110,bac2015prc91} and \cite{viv2024fbs65}, denoted with the blue solid and dashed lines in Fig. \ref{fig:lineshapeang}, respectively) while, a second one with more simplified Hamiltonians (\cite{hiy2004prc70} and \cite{mei2024prl132}, denoted with the gray dashed and solid lines in Fig. \ref{fig:lineshapeang}, respectively). All four theories were used in the past to describe the transition form factor probed by electron scattering data. Overall, the better agreement with experimental data was found for the calculations adopting the chiral EFT densities. Details are given in Ref. \cite{cap2026nat17}. In the Supplementary Information of the same article one can find details on the reaction theory formalism used, the double-folding model, the densities used, the adopted potentials and the ab initio theories used. \par

\section{Summary and future perspectives}
The new study recently published in Nature Communications \cite{cap2026nat17} allows for a modern characterization of the $^4$He(0$^+_2$) resonance with unprecedented sensitivity, providing also strong constraints for present and forthcoming models of nuclear Hamiltonian. The comparison of the new experimental angular distributions with the calculated ones, combined with a full set of experimental observables within a multi-channel analysis, yield crucial information exposing the current theoretical limitations and defining the direction towards future progresses. Further experimental data are needed to place tighter constraints on the theory, motivating our upcoming measurements. The main future goal is the full ab initio description of the problem significantly advancing the modeling of open quantum systems.

\section*{Acknowledgements}
We warmly acknowledge enlightening discussions with Prof. H. Lenske, Prof. N. Barnea, Prof. W. Leidemann, and the late Prof. A. Vitturi. We warmly acknowledge Prof. E. Hiyama, Prof. U.-G Meißner, and Dr. S. Shen for providing us with their density distributions. We warmly acknowledge the technical staff of INFN-LNS for their support and M. D’ Andrea for the technical support with the OSCAR setup.

\section*{Funding statement}
The project has received funding from the European Research Council (ERC) under the European Union’s Horizon 2020 research and innovation programme (grant agreement No. 714625). S. Bacca acknowledges support by the Deutsche Forschungsgemeinschaft (DFG) through the Cluster of Excellence “Precision Physics, Fundamental Interactions, and Structure of Matter” PRISMA$^{++}$ (Project ID 39083149) and through CRC1660: Hadrons and Nuclei as discovery tools (Project No. 514321794). L. C. Chamon acknowledges financial support by Fundação de Amparo à Pesquisa do Estado de São Paulo (FAPESP) Proc. No 2019/07767-1, Conselho Nacional de Desenvolvimento Científico e Tecnológico (CNPq) Proc. No 302072/2022-5, and project INCT-FNA Proc. No 464898/2014-5.

\bibliography{HNPS-refs}

@article{cap2026nat17,
    title={Probing nuclear interactions à la {R}utherford: insights on {$^4$He} from $\alpha$ scattering},
    volume={17},
    DOI={10.1038/s41467-026-74761-y},
    journal={Nature Communications},
    author={Cappuzzello, F. and Soukeras, V. and Bacca, S. and others},
    year={2026},
    pages={8003}
}

@book{ili2007,
  author		= "C. Iliadis",
  title	    = "Nuclear Physics of Stars",
  address		= "Weinheim",
  publisher		= "Wiley",
  year			= "2007"
}

@article{fre2010sch5,
  author = {M. Freer},
  journal = {Scholarpedia (Ed. N. Alamanos)},
  volume = {5},
  pages = {9652},
  year = {2010},
  doi = {10.4249/scholarpedia.9652},
  title = { Clusters in nuclei}
}

@article{kam2001prc64,
  title = {Benchmark test calculation of a four-nucleon bound state},
  author = {Kamada, H. and Nogga, A. and Gl\"ockle, W. and Hiyama, E. and Kamimura, M. and Varga, K. and Suzuki, Y. and Viviani, M. and Kievsky, A. and Rosati, S. and Carlson, J. and Pieper, Steven C. and Wiringa, R. B. and Navr\'atil, P. and Barrett, B. R. and Barnea, N. and Leidemann, W. and Orlandini, G.},
  journal = {Phys. Rev. C},
  volume = {64},
  pages = {044001},
  numpages = {8},
  year = {2001},
  publisher = {American Physical Society},
  doi = {10.1103/PhysRevC.64.044001},
}

@article{pud1995prl74,
  title = {{Quantum Monte Carlo Calculations of $\mathit{A}\ensuremath{\le}6$ Nuclei}},
  author = {Pudliner, B. S. and Pandharipande, V. R. and Carlson, J. and Wiringa, R. B.},
  journal = {Phys. Rev. Lett.},
  volume = {74},
  pages = {4396--4399},
  numpages = {0},
  year = {1995},
  publisher = {American Physical Society},
  doi = {10.1103/PhysRevLett.74.4396},
}

@article{wir1995prc51,
  title = {Accurate nucleon-nucleon potential with charge-independence breaking},
  author = {Wiringa, R. B. and Stoks, V. G. J. and Schiavilla, R.},
  journal = {Phys. Rev. C},
  volume = {51},
  pages = {38--51},
  numpages = {0},
  year = {1995},
  publisher = {American Physical Society},
  doi = {10.1103/PhysRevC.51.38},
}

@article{epe2009rmp91,
    author = "Epelbaum, Evgeny and Hammer, Hans-Werner and Mei\ss{}ner, Ulf-G.",
    title = "{Modern Theory of Nuclear Forces}",
    eprint = "0811.1338",
    archivePrefix = "arXiv",
    primaryClass = "nucl-th",
    reportNumber = "HISKP-TH-08-18, FZJ-IKP-TH-2008-20",
    doi = "10.1103/RevModPhys.81.1773",
    journal = "Rev. Mod. Phys.",
    volume = "81",
    pages = "1773--1825",
    year = "2009"
}

@article{ham2020rmp92,
  title = {Nuclear effective field theory: Status and perspectives},
  author = {Hammer, H.-W. and K\"onig, Sebastian and van Kolck, U.},
  journal = {Rev. Mod. Phys.},
  volume = {92},
  pages = {025004},
  numpages = {66},
  year = {2020},
  publisher = {American Physical Society},
  doi = {10.1103/RevModPhys.92.025004},
}

@article{mar2021prc103,
  title = {Light nuclei with semilocal momentum-space regularized chiral interactions up to third order},
  author = {Maris, P. and Epelbaum, E. and Furnstahl, R. J. and Golak, J. and Hebeler, K. and H\"uther, T. and Kamada, H. and Krebs, H. and Mei\ss{}ner, Ulf-G. and Melendez, J. A. and Nogga, A. and Reinert, P. and Roth, R. and Skibinski, R. and Soloviov, V. and Topolnicki, K. and Vary, J. P. and Volkotrub, Yu. and Wita\l{}a, H. and Wolfgruber, T.},
  collaboration = {LENPIC Collaboration},
  journal = {Phys. Rev. C},
  volume = {103},
  pages = {054001},
  numpages = {20},
  year = {2021},
  publisher = {American Physical Society},
  doi = {10.1103/PhysRevC.103.054001},
}

@article{kie2008jpg35,
    author = "Kievsky, A. and Rosati, S. and Viviani, M. and Marcucci, L.E. and Girlanda, L.",
    title = "{A High-precision variational approach to three- and four-nucleon bound and zero-energy scattering states}",
    eprint = "0805.4688",
    archivePrefix = "arXiv",
    primaryClass = "nucl-th",
    doi = "10.1088/0954-3899/35/6/063101",
    journal = "J. Phys. G",
    volume = "35",
    pages = "063101",
    year = "2008"
}

@article{due2025prc,
  title = {Excited state of the $\ensuremath{\alpha}$ particle: A benchmark study},
  author = {Duerinck, P.-Y. and Deltuva, A. and Dohet-Eraly, J. and Gattobigio, M. and Kievsky, A. and Lazauskas, R. and Likandrovas, D. and Viviani, M.},
  journal = {Phys. Rev. C},
  volume = {112},
  pages = {044001},
  numpages = {9},
  year = {2025},
  publisher = {American Physical Society},
  doi = {10.1103/jcd4-8jh8},
  eprint         = "2508.08181"
}

@article{hiy2004prc70,
  title = {Four-body calculation of the first excited state of $^{4}\mathrm{He}$ using a realistic $NN$ interaction: $^{4}\mathrm{He}(e,{e}^{\ensuremath{'}})^{4}\mathrm{He}({0}_{2}^{+})$ and the monopole sum rule},
  author = {Hiyama, E. and Gibson, B. F. and Kamimura, M.},
  journal = {Phys. Rev. C},
  volume = {70},
  pages = {031001},
  numpages = {5},
  year = {2004},
  publisher = {American Physical Society},
  doi = {10.1103/PhysRevC.70.031001},
}

@article{bac2013prl110,
  title = {Isoscalar Monopole Resonance of the Alpha Particle: A Prism to Nuclear Hamiltonians},
  author = {Bacca, Sonia and Barnea, Nir and Leidemann, Winfried and Orlandini, Giuseppina},
  journal = {Phys. Rev. Lett.},
  volume = {110},
  pages = {042503},
  numpages = {5},
  year = {2013},
  publisher = {American Physical Society},
  doi = {10.1103/PhysRevLett.110.042503},
}

@article{Aoy2016ptep2016,
    author = {Aoyama, Shigeyoshi},
    title = "{A theoretical treatment of four-body resonances by using the complex scaling method}",
    journal = {Progress of Theoretical and Experimental Physics},
    volume = {2016},
    number = {12},
    pages = {123D01},
    year = {2016},
    issn = {2050-3911},
    doi = {10.1093/ptep/ptw171},
    eprint = {https://academic.oup.com/ptep/article-pdf/2016/12/123D01/10436393/ptw171.pdf},
}

@article{viv2020prc102,
  title = {$n+^{3}\mathrm{H},$ $p+^{3}\mathrm{He},$ $p+^{3}\mathrm{H},$ and $n+^{3}\mathrm{He}$ scattering with the hyperspherical harmonic method},
  author = {Viviani, M. and Girlanda, L. and Kievsky, A. and Marcucci, L. E.},
  journal = {Phys. Rev. C},
  volume = {102},
  pages = {034007},
  numpages = {32},
  year = {2020},
  publisher = {American Physical Society},
  doi = {10.1103/PhysRevC.102.034007},
}

@article{mic2023prl131,
  title = {Description of the Proton-Decaying ${0}_{2}^{+}$ Resonance of the $\ensuremath{\alpha}$ Particle},
  author = {Michel, N. and Nazarewicz, W. and P\l{}oszajczak, M.},
  journal = {Phys. Rev. Lett.},
  volume = {131},
  pages = {242502},
  numpages = {6},
  year = {2023},
  publisher = {American Physical Society},
  doi = {10.1103/PhysRevLett.131.242502},
}

@article{mei2024prl132,
  title = {Ab Initio Calculation of the Alpha-Particle Monopole Transition Form Factor},
  author = {Mei\ss{}ner, Ulf-G. and Shen, Shihang and Elhatisari, Serdar and Lee, Dean},
  journal = {Phys. Rev. Lett.},
  volume = {132},
  pages = {062501},
  numpages = {5},
  year = {2024},
  publisher = {American Physical Society},
  doi = {10.1103/PhysRevLett.132.062501},
}

@article{fro1965pl19,
title = {Inelastic electron scattering from the alpha particle},
journal = {Physics Letters},
volume = {19},
pages = {155-157},
year = {1965},
issn = {0031-9163},
doi = {https://doi.org/10.1016/0031-9163(65)90756-0},
author = {R. Frosch and R.E. Rand and M.R. Yearian and H.L. Crannell and L.R. Suelzle}
}

@article{fro1968npa110,
title = {Inelastic electron scattering from $^4${He}},
journal = {Nuclear Physics A},
volume = {110},
pages = {657-673},
year = {1968},
issn = {0375-9474},
doi = {https://doi.org/10.1016/0375-9474(68)90379-5},
author = {R.F. Frosch and R.E. Rand and Hall Crannell and J.S. McCarthy and L.R. Suelzle and M.R. Yearian},
}

@article{wal1970plb31,
title = {Excitation of $^4${He} by inelastic electron scattering at low momentum transfer},
journal = {Physics Letters B},
volume = {31},
pages = {442-444},
year = {1970},
issn = {0370-2693},
doi = {https://doi.org/10.1016/0370-2693(70)90148-6},
author = {Th. Walcher},
}

@article{kob1983npa405,
title = {Excitation of the quasi-bound state in $^4${He} by electron scattering at medium momentum transfer},
journal = {Nuclear Physics A},
volume = {405},
pages = {648-652},
year = {1983},
issn = {0375-9474},
doi = {https://doi.org/10.1016/0375-9474(83)90523-7},
author = {G. Köbschall and C. Ottermann and K. Maurer and K. Röhrich and Ch. Schmitt and V.H. Walther},
}

@article{keg2023prl130,
  title = {Measurement of the $\ensuremath{\alpha}$-Particle Monopole Transition Form Factor Challenges Theory: A Low-Energy Puzzle for Nuclear Forces?},
  author = {Kegel, S. and Achenbach, P. and Bacca, S. and Barnea, N. and others},
  journal = {Phys. Rev. Lett.},
  volume = {130},
  pages = {152502},
  numpages = {6},
  year = {2023},
  publisher = {American Physical Society},
  doi = {10.1103/PhysRevLett.130.152502},
}

@article{Wil1966,
  title = {Continuum Resonances in {${\mathrm{He}}^{4}(p, {p}^{\ensuremath{'}}){\mathrm{He}}^{4*}$}},
  author = {Williams, Lawrence E.},
  journal = {Phys. Rev.},
  volume = {144},
  pages = {815--822},
  numpages = {0},
  year = {1966},
  publisher = {American Physical Society},
  doi = {10.1103/PhysRev.144.815},
}

@article{gro1969pr178,
  title = {Investigation of the Reaction $^{4}\mathrm{He}$ ($^{4}\mathrm{He}$, $^{4}\mathrm{He}$) $^{4}\mathrm{He}$* at 64 {MeV}},
  author = {Gross, E. E. and Hungerford, E. V. and Malanify, J. J. and Pugh, H. G. and Watson, J. W.},
  journal = {Phys. Rev.},
  volume = {178},
  pages = {1584--1590},
  numpages = {0},
  year = {1969},
  publisher = {American Physical Society},
  doi = {10.1103/PhysRev.178.1584},
}

@article{bau1981npa368,
title = {The $\alpha*$ and the neutron scattering lengths of $^3${He}},
journal = {Nuclear Physics A},
volume = {368},
pages = {189-200},
year = {1981},
issn = {0375-9474},
doi = {https://doi.org/10.1016/0375-9474(81)90681-3},
author = {M. Baumgartner and H.P. Gubler and M. Heller and G.R. Plattner and W. Roser and I. Sick},
}

@article{til1992npa541,
title = {Energy levels of light nuclei {A = 4}},
journal = {Nuclear Physics A},
volume = {541},
pages = {1-104},
year = {1992},
issn = {0375-9474},
doi = {https://doi.org/10.1016/0375-9474(92)90635-W},
author = {D.R. Tilley and H.R. Weller and G.M. Hale},
}

@article{sou2021epjw252,
author = {{V. Soukeras} and {F. Cappuzzello} and {M. Cavallaro} and others},
title = {{Study of the $^4$He($^4$He,$^4$He)$^4$He$^*$ inelastic scattering at the MAGNEX facility}},
DOI= "10.1051/epjconf/202125204007",
journal = {EPJ Web Conf.},
year = 2021,
volume = 252,
pages = "04007",
}

@article{sou2023jpcs2586,
doi = {10.1088/1742-6596/2586/1/012033},
year = {2023},
publisher = {IOP Publishing},
volume = {2586},
pages = {012033},
author = {Soukeras, V and Cappuzzello, F and others},
title = {{Revisiting the $^4$He($^4$He,$^4$He)$^4$He$^*$ inelastic scattering at the MAGNEX facility}},
journal = {Journal of Physics: Conference Series},
}

@article{cap2016epja52,
author = {Cappuzzello, F. and Agodi, C. and Carbone, D. and Cavallaro, M.},
title = {The {MAGNEX} spectrometer: Results and perspectives},
DOI= "10.1140/epja/i2016-16167-1",
journal = {Eur. Phys. J. A},
year = 2016,
volume = 52,
pages = "167",
}

@article{tor2021nima989,
title = {An upgraded focal plane detector for the {MAGNEX} spectrometer},
journal = {Nuclear Instruments and Methods in Physics Research Section A: Accelerators, Spectrometers, Detectors and Associated Equipment},
volume = {989},
pages = {164918},
year = {2021},
issn = {0168-9002},
doi = {https://doi.org/10.1016/j.nima.2020.164918},
author = {D. Torresi and O. Sgouros and V. Soukeras and others},
}

@article{del2018nima877,
title = {{OSCAR}: A new modular device for the identification and correlation of low energy particles},
journal = {Nuclear Instruments and Methods in Physics Research Section A: Accelerators, Spectrometers, Detectors and Associated Equipment},
volume = {877},
pages = {227-237},
year = {2018},
issn = {0168-9002},
author = {D. Dell’Aquila and I. Lombardo and G. Verde and others},
doi = {https://doi.org/10.1016/j.nima.2017.09.046}
}

@article{sou2024epjw304,
author = {{Soukeras, V.} and {Cappuzzello, F.} and {Agodi, C.} and {Becker, H -W.} and {Brischetto, G. A.} and {Calabrese, S.} and {Carbone, D.} and {Cavallaro, M.} and {Ciampi, C.} and {Cicerchia, M.} and {Cinausero, M.} and {Ciraldo, I.} and {Dell’Aquila, D.} and {Fisichella, M.} and {Frosin, C.} and {Hacisalihoglu, A.} and {Hilcker, M.} and {Kucuk, Y.} and {Lombardo, I.} and {Marchi, T.} and {Sgouros, O.} and {Spatafora, A.} and {Torresi, D.} and {Vigilante, M.} and {Yildirim, A.}},
title = {{Probing the properties of the 0$^+_2$ state of $^4$He via $^4$He + $^4$He elastic and exclusive inelastic scattering measurements}},
DOI= "10.1051/epjconf/202430401006",
journal = {EPJ Web Conf.},
year = 2024,
volume = 304,
pages = "01006",
}

@article{cap2011nima638,
title = {Measuring the ions momentum vector with a large acceptance magnetic spectrometer},
journal = {Nuclear Instruments and Methods in Physics Research Section A: Accelerators, Spectrometers, Detectors and Associated Equipment},
volume = {638},
pages = {74-82},
year = {2011},
issn = {0168-9002},
doi = {https://doi.org/10.1016/j.nima.2011.02.045},
author = {F. Cappuzzello and D. Carbone and M. Cavallaro},
}

@article{cap2010nima621,
title = {A particle identification technique for large acceptance spectrometers},
journal = {Nuclear Instruments and Methods in Physics Research Section A: Accelerators, Spectrometers, Detectors and Associated Equipment},
volume = {621},
pages = {419-423},
year = {2010},
issn = {0168-9002},
doi = {https://doi.org/10.1016/j.nima.2010.05.027},
author = {F. Cappuzzello and M. Cavallaro and A. Cunsolo and A. Foti and D. Carbone and S.E.A. Orrigo and M.R.D. Rodrigues},
}

@book{har2001,
    author = {Harakeh, Muhsin N. and van der Woude, Adriaan},
    isbn = {9780198517337},
    title = {Giant Resonances: Fundamental High-Frequency Modes of Nuclear Excitation},
    publisher = {Oxford University Press},
    year = {2001},
    address ={Oxford}
}

@article{sgo2017epja53,
author = {{O. Sgouros} and {V. Soukeras} and {A. Pakou}},
title = {{MULTIP : A Multi purpose simulation Monte Carlo algorithm for two- and three-body reaction kinematics}},
DOI= "10.1140/epja/i2017-12359-5",
journal = {Eur. Phys. J. A},
year = 2017,
volume = 53,
pages = "165",
}

@article{fan1961pr124,
  title = {Effects of Configuration Interaction on Intensities and Phase Shifts},
  author = {Fano, U.},
  journal = {Phys. Rev.},
  volume = {124},
  pages = {1866--1878},
  numpages = {0},
  year = {1961},
  publisher = {American Physical Society},
  doi = {10.1103/PhysRev.124.1866},
}

@article{cav2017prl118,
  title = {Investigation of the $^{10}\mathrm{Li}$ shell inversion by neutron continuum transfer reaction},
  author = {Cavallaro, M. and De Napoli, M. and Cappuzzello, F. and others},
  journal = {Phys. Rev. Lett.},
  volume = {118},
  pages = {012701},
  numpages = {5},
  year = {2017},
  publisher = {American Physical Society},
  doi = {10.1103/PhysRevLett.118.012701},
}

@article{bac2015prc91,
  title = {Examination of the first excited state of $^{4}\mathrm{He}$ as a potential breathing mode},
  author = {Bacca, Sonia and Barnea, Nir and Leidemann, Winfried and Orlandini, Giuseppina},
  journal = {Phys. Rev. C},
  volume = {91},
  pages = {024303},
  numpages = {5},
  year = {2015},
  publisher = {American Physical Society},
  doi = {10.1103/PhysRevC.91.024303},
}

@article{viv2024fbs65,
  title = {Study of the Alpha-particle Monopole Transition form Factor},
  author = {Viviani, M. and Kievsky, A. and Marcucci, L. E. and Girlanda, L.},
  journal = {Few Body Systems},
  volume = {65},
  pages = {74},
  year = {2024},
  doi = {10.1007/s00601-024-01940-2},
  archivePrefix = "arXiv",
  eprint = "2406.00653",
}

\end{document}